# A machine-checked research foundation for cumulative fracture mechanics

Yan Chen[1,*], Kai Kang[1], Yuhan Shen[1], Teng Tu[1] and Yilun Liu[1,*]

[1] Laboratory for Multiscale Mechanics and Medical Science, SV LAB, School of Aerospace, Xi'an Jiaotong University, Xi'an 710049, China

* Corresponding authors.

E-mail: yanchen@xjtu.edu.cn (Y. Chen), yilunliu@mail.xjtu.edu.cn (Y. Liu)

## Abstract

For over a century, fracture mechanics has guided quantitative predictions of material and structural failure. Yet its analytical theory remains scattered across decades of literature, making it difficult to compose for complex, coupled problems where hidden domain and material assumptions, differing conventions and numerical handoffs can fail silently. Here we introduce *fracture_lean*, a machine-checked research foundation separating a pre-constitutive mathematical core, an open theory and method pool, and independent problem modules. Lean verifies that source conversions reconstruct invariant physical observables while keeping modeling choices explicit, and a bidirectional human–AI workflow links proof search with independent numerical checks and lemma return. Six studies across elastic, interfacial, diffusive and viscoelastic regimes demonstrate theory composition, conditional transfer, reusable estimates and retained reduced-model failures. By separating kernel-checked deduction from physical validation, *fracture_lean* makes dependencies, conventions and evidence boundaries inspectable, establishing an extensible foundation for community-scale cumulative research in fracture and continuum mechanics.

Since Griffith linked material failure to the balance between elastic strain energy and surface creation, fracture mechanics has underpinned the design of aerospace, civil, energy, microelectronic and biological structures [1]. Over the past century, its theory has combined continuum elasticity, complex analysis, configurational balances and initiation criteria with numerical verification [2–6]. Its closed-form solutions give exact parameter dependence and benchmark numerical methods, but most assume homogeneous materials and simple geometries. As the field enters heterogeneous, nanoscale and multiphysics regimes, these assumptions are continually tested [1], and frontier questions often draw on theories scattered across decades of literature. Because sources seldom state all domain, boundary and constitutive assumptions, combining them demands expertise and can fail silently. Turning this theory into a verifiable, composable foundation for harder continuum problems and AI-assisted discovery is therefore a central challenge.

Interactive theorem proving offers a route to this foundation, because a theorem cannot be invoked until a small trusted kernel verifies its premises [7]. Lean 4 and Mathlib show that tens of thousands of mathematical results can accumulate coherently when callable by name [7,8]. Libraries in high-energy and chemical physics show that scientific concepts can share formal definitions [9,10], formal reconstruction has uncovered published errors [11], and AI proof search is making formalization practical [12–15]. For fracture mechanics, combining formal verification with AI-assisted proof search enables a cumulative cycle: encode analytical knowledge once in a verified foundation, prove new results atop it, and return general structures for later studies.

Unlike a mathematical theorem, a fracture result describes physical quantities, and its applicability depends on the material law and conventions of its source. Carrying this cycle into fracture mechanics therefore raises three coupled challenges. First, formalizing fracture must handle both singular near-tip fields and explicit material dependence, a combination absent from simpler formal physics benchmarks [15]. Mathematically, the unknowns are displacement and stress fields over cracked domains, where fields are singular at the crack tip [2,3] and weak solutions can lack pointwise values on interior curves. Physically, the same balance equations can pair with different constitutive models, and even one balance law changes form across materials, for example by gaining a bulk source term in graded media [4,5,16]. Second, published formulations differ in coordinate orientation, shear sign or interface reference length without algebraic error [17]. Such mismatches become harder to detect when theories are chained across physics-informed surrogates [18], multi-agent solvers [19], symbolic discovery engines [20–22] and callable paper-agents [23,24], whose compatible numerical formats leave physical meaning unchecked [25]. Third, automated proof search readily discharges circular or weak goals [12,13], so formalization cannot replace physical judgment. A research foundation must therefore separate deductive validity, semantic alignment and physical applicability, with humans fixing assumptions, observables and scope while AI discharges kernel-checked local proofs.

Here we introduce *fracture_lean*, a machine-checked research foundation built around this separation. Its architecture decouples a pre-constitutive shared core of recurring mathematical structures, an open pool of literature theories with explicit hypotheses, and independent problem modules keeping kernel-checked deductions apart from external premises and numerical evidence. Source conventions are checked by reconstructing invariant physical observables instead of matching data types, while a bidirectional human–AI workflow links problem formulation, proof construction, numerical comparison and lemma return. Six studies across elastic, interfacial, diffusive and viscoelastic regimes show that this foundation transfers across physics without problem-specific tailoring, yielding new analytical results on branched-crack convergence radii, global-to-local non-identifiability and set-valued frictional initiation.

# Results

## A layered architecture for cumulative fracture research

To make reuse cumulative instead of ad hoc, *fracture_lean* organizes fracture theory into three decoupled layers (**Fig. 1a**). The Lean 4 shared core supplies material-free building blocks (flux balances, convention transforms, abstract criteria and operator estimates). The open pool organizes 18 domain directions across six thematic groups (D01–D18; full inventory in Supplementary Section S1 and Table S1), each stating a theory’s hypotheses and bridging to core objects. Independent problem modules prescribe geometry, loading, material law and observables so missing ingredients surface as exact mathematical obligations, while proved general lemmas can return to the core. In the current release, the library contains 1,005 Lean modules and 551 kernel-checked foundation claims, with human review tracked separately from compilation (Methods and Supplementary Section S2).

Reuse across physical regimes requires sharing a mathematical balance that holds before any constitutive assumption is imposed. **Fig. 1b** illustrates this principle with one example, a cut annulus enclosing a crack tip. Divergence calculus in the shared core proves a single material-free identity relating the fluxes through the outer circle, the inner circle and the slit faces to a bulk source inside the annulus: $\Phi_{\text{out}} - \Phi_{\text{in}} + F_{\text{faces}} = S_{\text{bulk}}$. Constitutive relations and boundary conditions, which mathematics alone cannot supply, enter the pool as explicit physical premises that specialize this shared identity without repeating the divergence proof. Homogeneous linear elasticity (D01, D02) supplies equilibrium and traction-free faces ($S_{\text{bulk}} = 0$, $F_{\text{faces}} = 0$) to recover Eshelby–Rice path independence ($J_2 = J_1$) [4,26]. By contrast, a functionally graded solid (D09) retains a material-gradient source ($S_{\text{bulk}} \neq 0$) and yields $J_2 - J_1 = S_{\text{bulk}}$ [16] (Supplementary Section S3, Fig. S1 and Listing S1). The design therefore separates library capacity from active use: the six studies here exercise seven of the 18 populated directions (Supplementary Section S4 and Table S2).

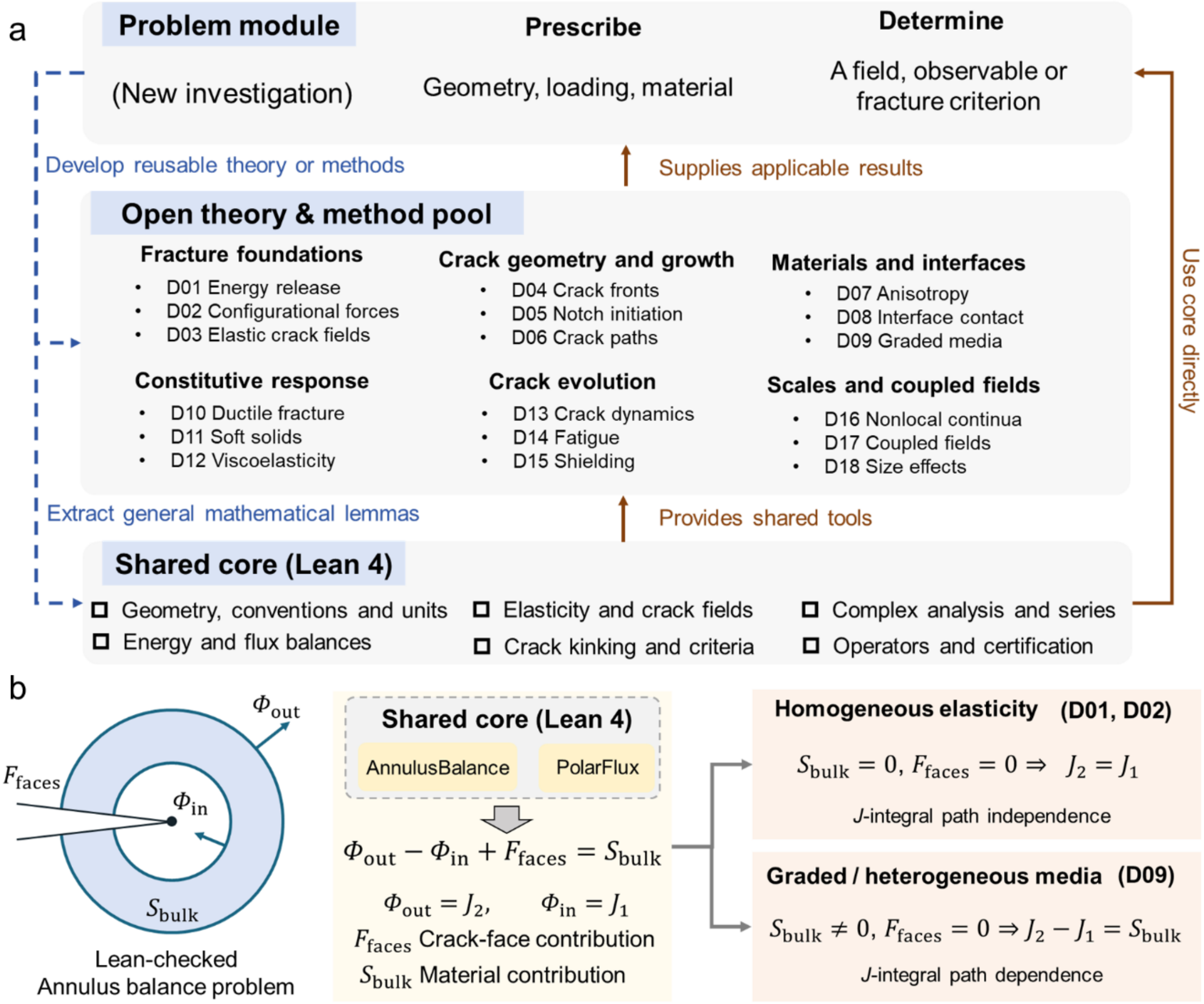

**Figure 1 | A layered architecture for cumulative fracture mechanics. a**, Problem modules can use the shared core directly or draw on the open pool of 18 populated domain theory directions spanning six thematic groups covering fracture foundations, crack geometry and growth, materials and interfaces, constitutive response, crack evolution, and scales and coupled fields (seven directions are actively exercised by the six studies here; Supplementary Tables S1 and S2), while general mathematical lemmas extracted from a problem can return to the core. **b**, Why the core can be shared. One material-free divergence identity in the shared core accounts for fluxes through two circles, their opposite outward normals, the slit faces and a bulk source. Physics enters only in the pool: homogeneous elasticity (D01, D02) supplies vanishing face and bulk terms to recover path independence, whereas a graded medium (D09) supplies a material-gradient source and gives the difference between contour integrals (Supplementary Section S3 and Fig. S1).

## Preserving physical meaning across source conventions

Knowledge accumulates across sources only when identical symbols denote the same physical quantity. Formulation differences fall into two categories, illustrated by three classical cases in **Fig. 2a** (Supplementary Section S5 and Table S3). Reversible representation conventions describe the same field under different coordinates, sign rules or normalizations and invert once axes and units agree. In homogeneous fracture (**Fig. 2a**(i)), Cotterell and Rice [27] (like our core) write $K = K_{\mathrm{I}} - iK_{\mathrm{II}}$, whereas Rice’s interfacial convention [17] uses $K = K_{\mathrm{I}} + iK_{\mathrm{II}}$, converted reversibly by complex conjugation without conflating energy laws. For a bimaterial interface crack (**Fig. 2a**(ii)), treatments choose different positive reference lengths, $\ell$ (Suo and Hutchinson [28]) versus $l'$ (Rice and Sih [29]), in the leading traction $(\sigma_{\mathrm{yy}} + i\sigma_{\mathrm{xy}}) = [\widehat{K}(l)/\sqrt{2\pi r}](r/l)^{i\varepsilon}$ at fixed $r > 0$ [17], where $\varepsilon$ is the oscillation index. Case

(iii) differs in kind: converting stress intensity to energy release rate depends on out-of-plane constraint [3], switching effective modulus between plane stress ($E^* = E$) and plane strain ($E^* = E/(1-\nu^2)$). Because this alters mechanics instead of notation, no adapter can bridge them, and the library retains such physical-model choices as explicit premises inherited by downstream theorems.

Because software data types conceal both kinds of mismatch, *fracture_lean* verifies physical meaning instead of format through the two-path test of **Fig. 2b**. A source quantity $x_{\mathrm{src}}$ is evaluated via both the source formula $Q_{\mathrm{src}}(x_{\mathrm{src}})$ and, after explicit conversion $x_{\mathrm{lib}} = C(x_{\mathrm{src}})$, the library formula $Q_{\mathrm{lib}}(x_{\mathrm{lib}})$, and Lean accepts $C$ only when both routes reconstruct the same physical observable. For the interface reference-length shift of **Fig. 2a**(ii) at fixed crack frame, material order, length unit and $r > 0$, requiring identical physical traction yields the phase-rotation law (Supplementary Section S5):

$$\widehat{K}(l') = \widehat{K}(l)e^{i\varepsilon \log(l'/l)}$$

This unit-magnitude rotation preserves $|\widehat{K}|$ (and energy release rate), whereas the reported opening component $K_{\mathrm{I}}$ generally changes under a nontrivial shift $l' = l$. Within **Fig. 2b** (Supplementary Section S5, Fig. S2 and Listing S2), Lean therefore checks modulus invariance, non-invariance of $K_{\mathrm{I}}$ and exact leading-traction reconstruction, catching wrong-sign phase rotations that modulus checks alone would miss.

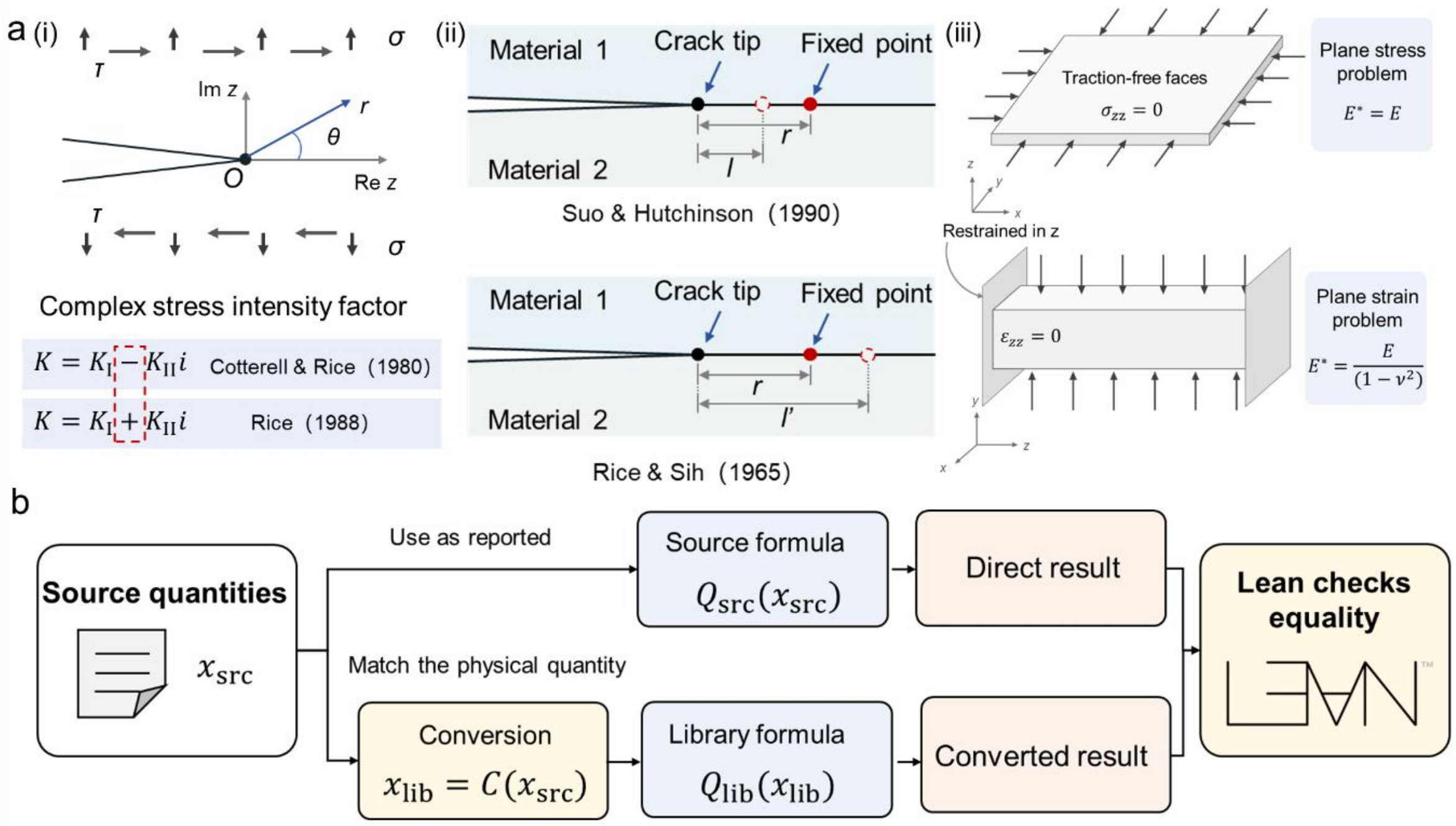

**Figure 2 | Distinguishing reversible source conventions from physical-model choices.** **a**, Representative classical fracture formulations separating reversible representation conventions from physical-model choices: (i) crack-tip coordinates and complex stress-intensity mode-II sign conventions (Cotterell & Rice 1980 [27] versus Rice 1988 [17]), (ii) positive interface reference lengths $\ell$ and $\ell'$ at a fixed observation point $r$ (Suo & Hutchinson 1990 [28] versus Rice & Sih 1965 [29]), and (iii) plane-stress versus plane-strain out-of-plane constraints, which alter the effective modulus $E^*$ and therefore cannot be bridged by a notation adapter. **b**, Observable-anchored verification workflow: a source quantity $x_{\mathrm{src}}$ is evaluated directly through the source formula $Q_{\mathrm{src}}(x_{\mathrm{src}})$ and, after explicit conversion $x_{\mathrm{lib}} = C(x_{\mathrm{src}})$, through the library formula $Q_{\mathrm{lib}}(x_{\mathrm{lib}})$. Lean accepts the adapter only when both paths reconstruct the same physical observable (Supplementary Section S5, Fig. S2 and Listing S2).

## A bidirectional human–AI proof and reuse cycle

Beyond certifying known theory, *fracture_lean* resolves new questions through a bidirectional human–AI workflow (**Fig. 3**). In the forward direction (**Fig. 3a**), each problem specifying geometry, loading, material law and observable undergoes human statement review (H1) to freeze explicit assumptions and a well-posed formal target (the claimed behavior must be proved for admissible solutions rather than assumed, and weak-solution observables rigorously defined, so automated provers cannot satisfy the target trivially [12,13]). Two parallel tracks follow: AI-assisted proof search, with every step checked by the Lean 4 kernel, and an independent numerical model of the same physical problem. Human scope review (H3, **Fig. 3a**) then evaluates proof scope alongside numerical agreement and discrepancies, reopening the physical model or extraction when needed without invalidating the conditional Lean theorem (gate H2 and review records: Methods, Supplementary Section S6 and Table S4).

In the return direction (**Fig. 3b**), a general proof step and its minimal assumptions are stripped of specimen-specific context and reproved in Lean as a reusable core lemma. When a new proof invokes it, Lean applies the lemma once all assumptions are proved or surfaces any unproved assumption as an explicit obligation. For example, abstracting Cauchy–Schwarz on any bounded linear operator $A$ satisfying $\langle v, Av \rangle \geq \gamma \|v\|^2$ for every state $v$ into the core lemma CoerciveOperator.norm_lower_bound ($\|Av\| \geq \gamma \|v\|$) lets any model supplying its own $\gamma > 0$ invoke it without importing foreign constitutive laws, as auxiliary proofs in the elastic (P2) and viscoelastic (P6) studies already do (Supplementary Section S4).

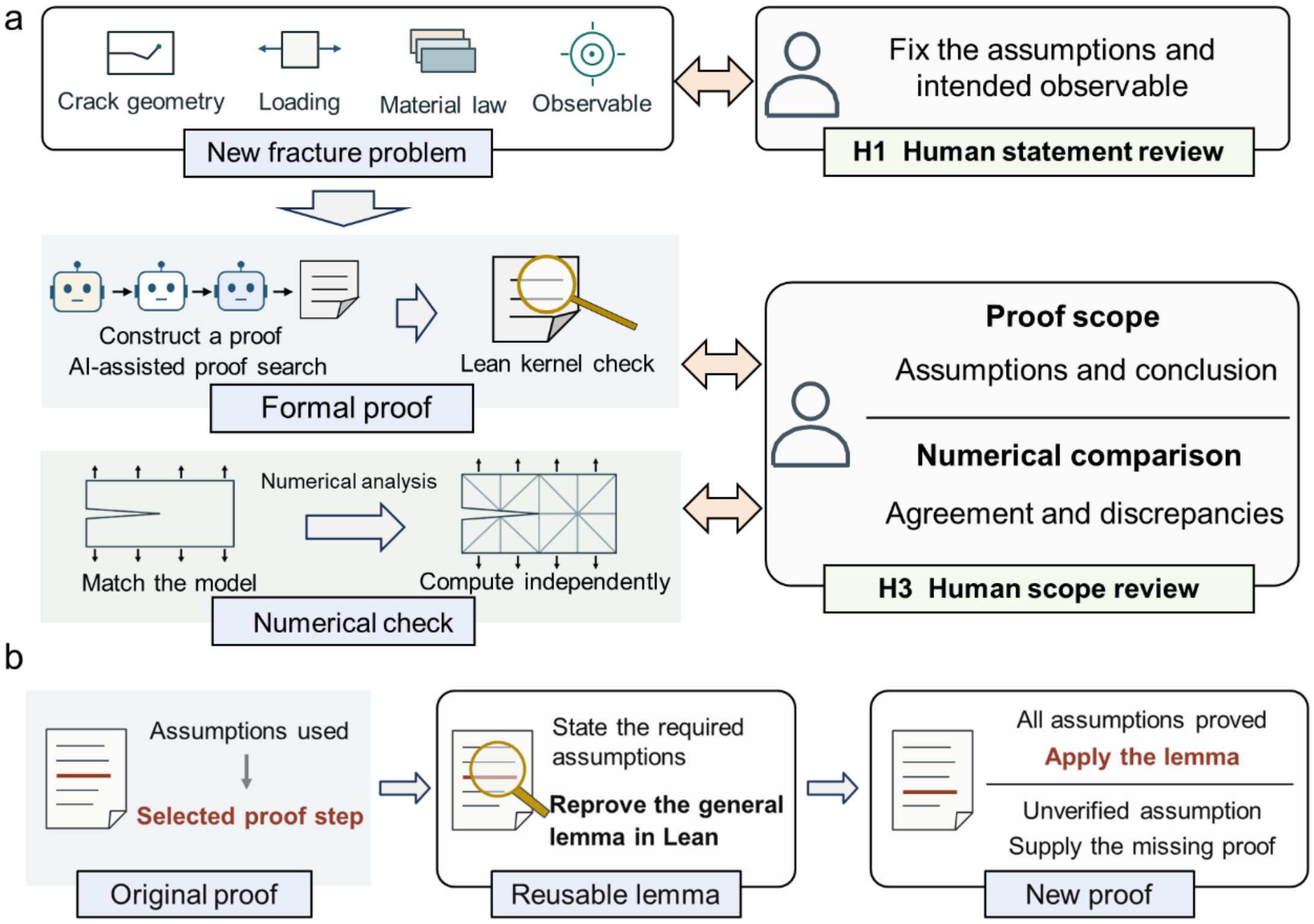

**Figure 3 | Governed bidirectional human–AI workflow for solving new fracture problems and promoting reusable core estimates.** **a**, Forward workflow for a new fracture problem. Crack geometry, loading, material law and target observable are iterated with human statement review (H1) to fix explicit assumptions and a non-vacuous formal target, which then drives two parallel tracks: AI-assisted proof search verified by the Lean kernel and an independent numerical check matched to the same physical model. Both tracks couple bidirectionally with human scope review (H3), which audits proof scope alongside numerical agreement and discrepancies (full governance gates and axiom audits are detailed in Methods and Supplementary Section S6). **b**, Return workflow: a selected proof step and its minimal assumptions are extracted from an original proof and reproved in Lean as a general reusable lemma. When invoked in a new proof, Lean applies the lemma once all assumptions are proved or isolates any unverified assumption as a missing obligation.

## New analytical results built on the foundation

To demonstrate how the layered library (**Fig. 1**), convention checks (**Fig. 2**) and bidirectional human–AI workflow (**Fig. 3**) operate in practice, we investigate six fracture problems, selected by the authors, across distinct physical regimes (Supplementary Section S7, Table S5 and Problems 1–6). Three detailed studies establish new analytical results in elastic and interfacial fracture (P1–P3), and three compact probes (P4–P6) show how the architecture extends to broader problem classes across the open pool.

**Branched crack-tip expansions (P1).** Truncated Williams expansions are widely fitted to extract stress intensity factors and higher-order terms, yet for branched cracks their convergence radius remains an open theoretical question [30,31]. We consider an infinite homogeneous linear-elastic plane with $M \geq 3$ equally spaced, traction-free star-crack arms of length $L$ under remote equibiaxial tension $\sigma$ (**Fig. 4a**), where the two nearest singularities from an outer tip are the central junction (distance $L$) and the adjacent tip ($2L\sin(\pi/M)$).

Combining conformal mapping with D03 linear-elastic theory yields the Williams coefficients from mapped Muskhelishvili potentials [30–32], and as for a straight crack [33] the convergence radius is set by the nearest singularity of the analytic continuation. Writing the regularized stress potential in local coordinate $u = \sqrt{z - z^*}$ ($z^* = L$) as $2u\Phi(z) = A(z) + uB(z)$ (**Fig. 4b**), the Taylor series of $A(z)$ and $B(z)$ collect the odd- and even-indexed coefficients with radii $R_A$ and $R_B$ in $z$. Letting $d^*$ be the shorter geometric distance, sector-matching shows $A(z)$ and $B(z)$ are analytic in $|z - z^*| < d^*$, while $B(z)$ has a non-removable boundary singularity: a non-real Mellin-transform pole at the junction when $M \leq 6$, and unbounded growth approaching an adjacent tip when $M \geq 6$ (Supplementary Problem 1). Passing these two classical results as explicit premises, Lean applies core series-radius lemmas to prove $R_A, R_B \geq d^*$ and $R_B \leq d^*$ (**Fig. 4c**), establishing the exact convergence radius

$$\rho_W = d^* = \min\{L, 2L\sin(\pi/M)\}$$

The limiting singularity therefore switches at $M = 6$, from the junction ($M < 6$) to a neighboring tip ($M > 6$, **Fig. 4d**). Finite-order numerical estimates show why a proof is needed (**Fig. 3a**): even at order 60 they overshoot the exact radius by 13.6% for $M = 5$ and undershoot by 2.6% for $M = 8$ (**Fig. 4e,f**). For $M \geq 5$ a neighboring arm enters the convergence disk, narrowing the physical displacement-fitting domain across that branch cut (Supplementary Problem 1, Eq. 39).

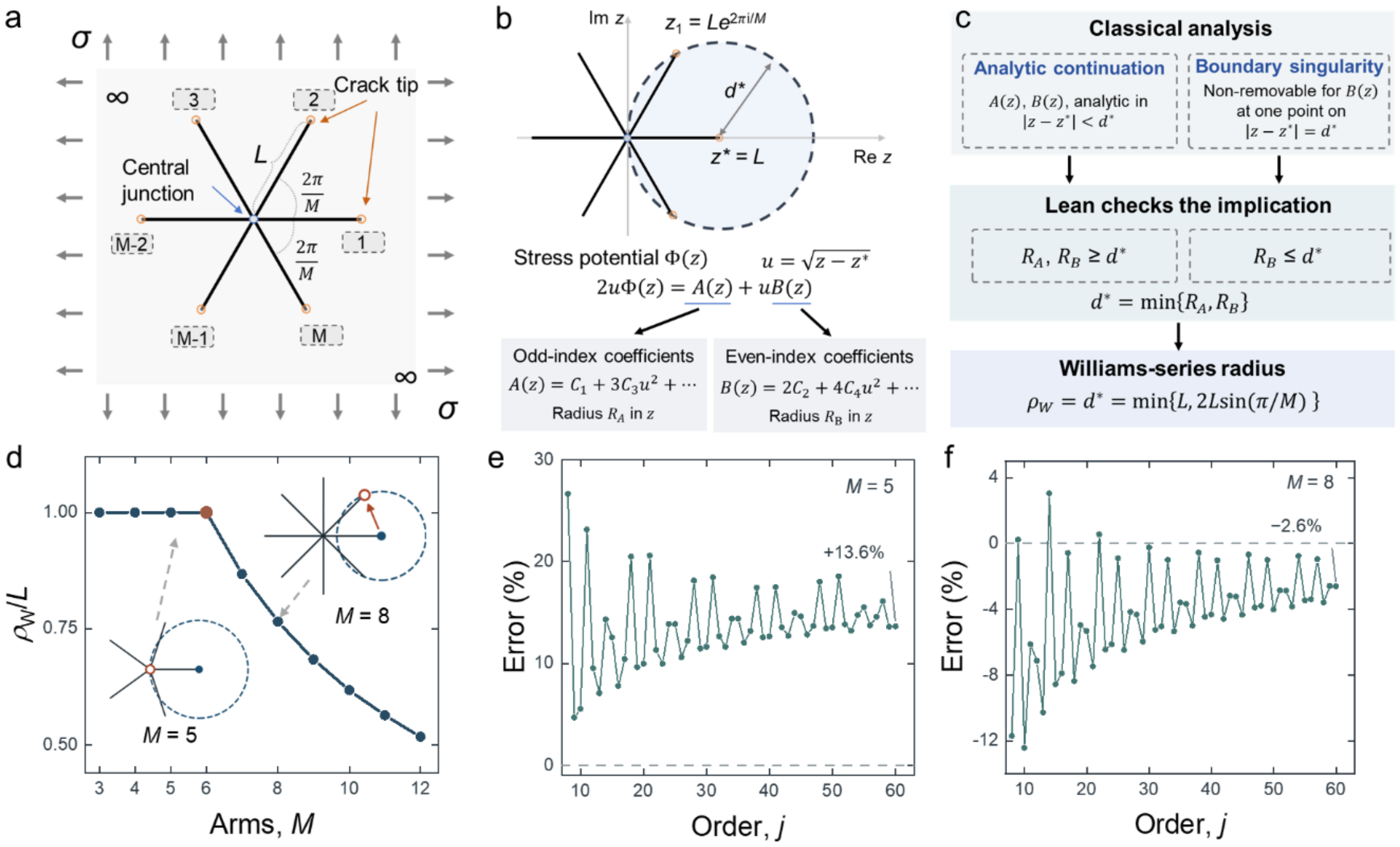

**Figure 4 | Convergence of the Williams expansion for regular star cracks.** **a,** Crack geometry and remote equibiaxial tension $\sigma$. **b,** Candidate disk centered at the selected tip $z^*$ and decomposition of the regularized stress potential into the Taylor series $A(z)$ and $B(z)$. **c,** Classical analytical premises, Lean-checked radius bounds and the resulting convergence radius. **d,** Exact normalized radius $\rho_W/L$ versus arm count $M$. Open orange markers in the insets identify the limiting singularity for $M = 5$ and $M = 8$. **e,f,** Signed relative errors $100(\hat{\rho}_j/\rho_W - 1)$ for $M = 5$ (**e**) and $M = 8$ (**f**) at orders $j = 8 - 60$. The estimate is $\hat{\rho}_j = L|f_j|^{-1/j}$, where $f_j$ is the coefficient of $t^j$ in $2B(z^* + Lt)/\sigma$ and $t$ is the distance ahead of the selected tip divided by $L$.

**Local near-tip responses versus global compliance (P2).** Global compliance is routinely used to infer crack state, so P2 asks whether it also fixes the local response: must two identically shaped cracked solids under the same outer traction and equal compliance share the same finite-radius near-tip displacement mode? Statement review (H1) excluded trivial non-equilibrium functions, requiring the displacement fields to solve elastic equilibrium for two admissible heterogeneous shear-modulus fields under identical outer traction (Supplementary Problem 2). We construct two slit unit disks under antiplane sidewall traction $g(\theta) = \sin\left(\frac{\theta}{2}\right)/\sqrt{2\pi}$ with traction-free crack faces (**Fig. 5a**, homogeneous compliance $C = 1$), keeping the core ($r < 1/4$) and collar ($r > 3/4$) homogeneous while perturbing shear modulus solely in $\frac{1}{4} < r < \frac{3}{4}$ as $\mu = 1 + w(r)(t\cos\theta + \beta)$ with opposite angular contrasts $t = \pm 1/20$ and separate radial compensations $\beta$ (**Fig. 5b**). Because the homogeneous reference field has angle-independent strain-energy density, the angular contrast shifts near-tip displacement at first order while its first-order compliance effect cancels, leaving $\beta$ to compensate the remaining higher-order change in compliance. Bounding finite-contrast remainders and applying the intermediate value theorem in Lean proves the existence of $\beta_+, \beta_- \in [0,1/400]$ such that

$$C_- = C_+ = 1, Q_- > 1 > Q_+, Q_- - Q_+ > \frac{223}{45000}$$

Here $Q(r)$ is the normalized amplitude of the $\sin(\theta/2)$ displacement mode on radius $r$, made rigorous for weak solutions by a canonical radial trace (**Fig. 5c**), whereas identifying it with a classical pointwise stress intensity factor ($K_{\mathrm{III}}$) requires higher derivative regularity [34,35] and remains open (Methods). Because the pool lacks weak-solution theory for cracked heterogeneous domains, the principal proof builds this Sobolev and trace machinery directly on Mathlib, while companion targets connect to D01 and D02 and an auxiliary bound uses the promoted core coercivity lemma (Supplementary Table S2). Subtracting circle identities at two radii cancels annular material integrals and extends $Q_\pm(r) = Q_\pm(1/4)$ across all $0 < r < \frac{1}{4}$ in the core. Independently (**Fig. 3a**), antiplane-constrained three-dimensional solid-element simulations tuned $\beta$ to match compliance within $5 \times 10^{-11}$ (**Fig. 5d**), reproducing the core displacement split (**Fig. 5e**, mode gap 0.01385 at $r = 1/4$) and near-constant $Q(r)$ profiles (**Fig. 5f**), while testing the constrained model instead of unconstrained three-dimensional fracture.

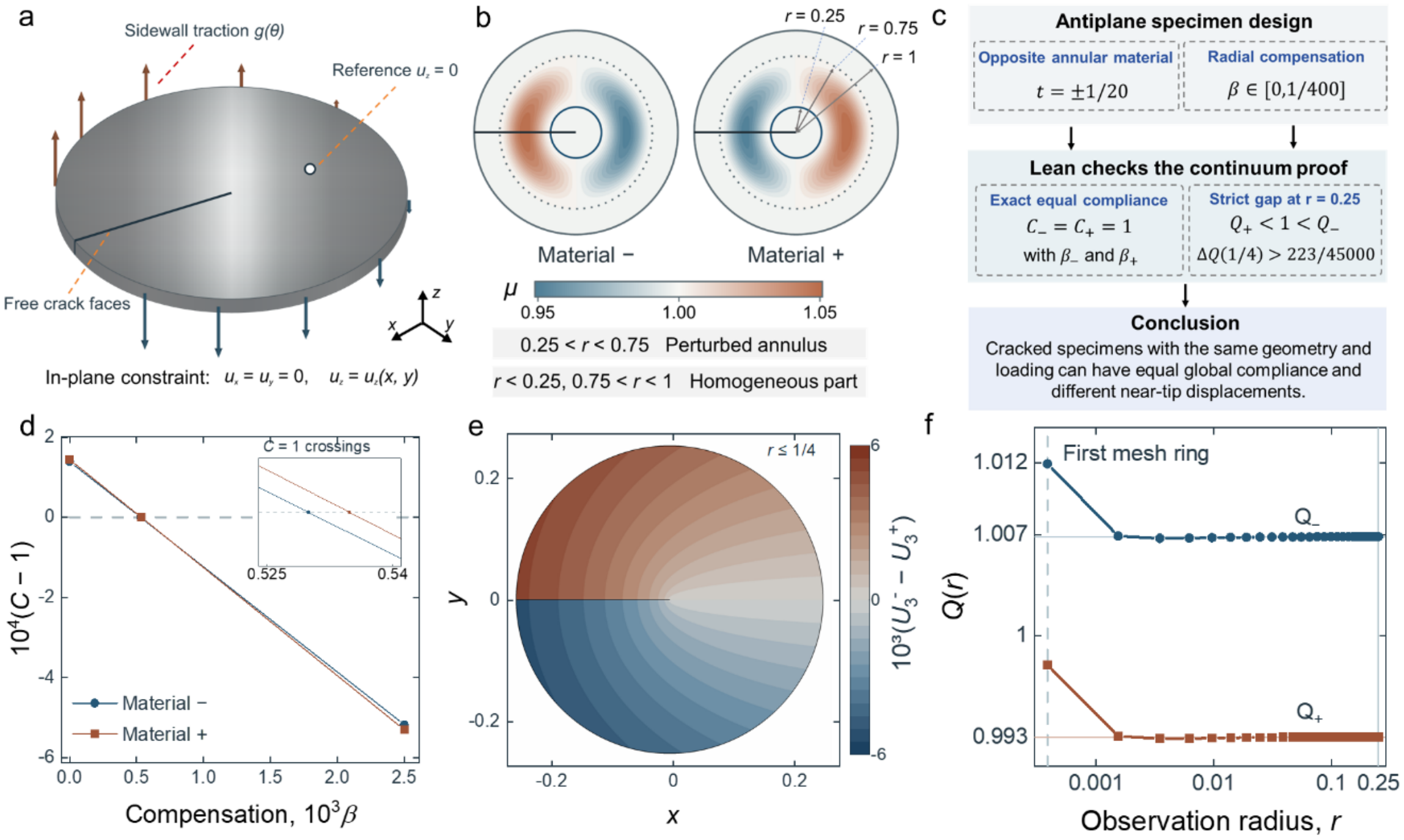

**Figure 5 | Equal global compliance with distinct near-tip displacements.** **a,** Slit disk with prescribed sidewall traction, traction-free crack faces and antiplane displacement constraints. The reference node fixes the out-of-plane translation. **b,** Shear-modulus fields for the two opposite angular contrasts. The inner core and outer collar have $\mu = 1$. **c,** Lean-checked construction of the equal-compliance pair and the strict displacement-mode gap at $r = 1/4$. **d,** Computed compliance as a function of radial compensation $\beta$. The inset resolves the two crossings at $C = 1$. **e,** Finite-element map of the scaled out-of-plane displacement difference $10^3(U_3^- - U_3^+)$ within the core. **f,** Normalized first angular displacement mode $Q(r)$ for each specimen. Markers indicate observation circles, and the dashed vertical line marks the first mesh ring.

**Admissible extensions at finite interface initiation (P3).** In finite fracture mechanics, crack onset occurs as a finite jump [6], and interfacial friction complicates the energy balance in composite delamination [36,37]. To test whether the minimum initiation load fixes a unique jump length, we analyze a closed sliding interface crack driven by a tangential displacement source fixed at distance $L$ ahead of the tip (**Fig. 6a**). Under Leguillon’s coupled criterion [6] (formalized in D05), a candidate extension $\Delta$ is admissible at initiation only when pre-jump shear traction reaches interface strength along the entire segment and the incremental energy release rate $G_{\mathrm{inc}}(K, \Delta)$ reaches resistance $G_{\mathrm{c}}$, where evaluating $G_{\mathrm{inc}}$ with the ERRM-1 frictional work law [36,37] is an explicit physical-model choice (**Fig. 2**).

Answering H1’s request for the complete admissible set (**Fig. 6b–d**), Lean shows that because pre-jump shear traction has an interior minimum, the required strength load $D(\Delta)$ reaches a plateau once that point is enclosed, whereas strict growth of $G_{\mathrm{inc}}(K, \Delta)$ with $\Delta$ at fixed $K$ makes the energy load for $G_{\mathrm{c}}$ strictly decreasing. Their unique crossing fixes minimum load $K_{\mathrm{c}}$ and shortest extension $\Delta_{\mathrm{c}}$. Relative to the plateau-onset resistance $G^*$, Lean proves that $G_{\mathrm{c}} < G^*$ admits only $\Delta_{\mathrm{c}}$, whereas $G_{\mathrm{c}} \geq G^*$ admits the entire interval $[\Delta_{\mathrm{c}}, L)$ at $K_{\mathrm{c}}$ (Supplementary Problem 3). Companion proofs invoke D05 for the far-source limit and D08 for the frictional sliding exponent.

Independent plane-strain contact finite-element checks (**Fig. 3a**) confirmed both regimes. At low resistance, $0.08L$ passed only strength and $0.14L$ only energy, placing interpolated onset at $0.110L$ against theoretical $0.107L$ (**Fig. 6e**). At high resistance, the shortest finite-element extension was $0.730L$ against $0.724L$, with both $0.76L$ and $0.95L$ admissible at one imposed displacement (**Fig. 6f**). Lean establishes the complete admissible set within ERRM-1, leaving dynamic length selection to a propagation model (Supplementary Section S7 and Fig. S3).

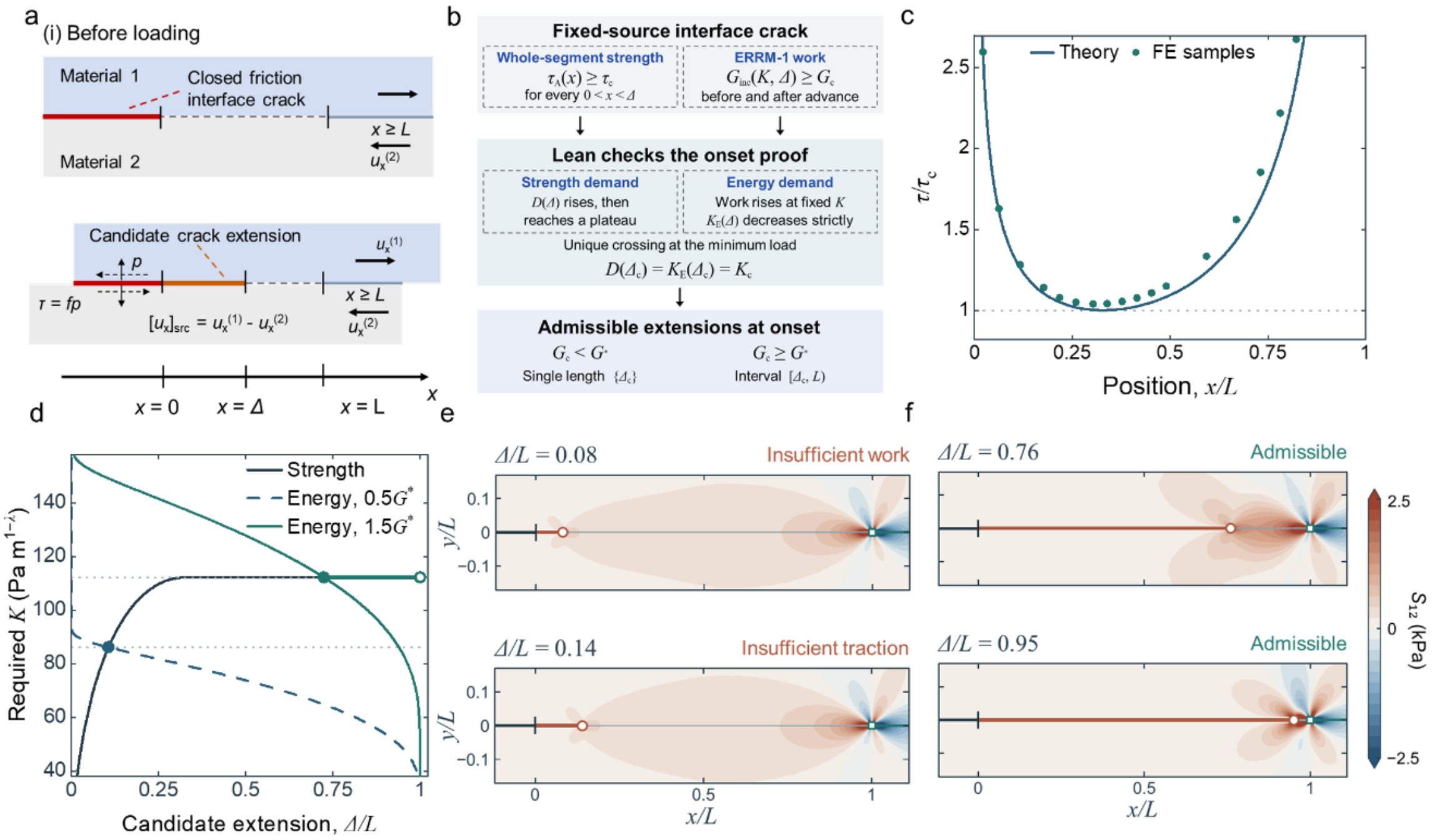

**Figure 6 | Admissible extensions of a frictional interface crack under fixed-source loading. a,** A tangential displacement jump is imposed for $x \geq L$, ahead of the original crack tip at $x = 0$. **b,** Outline of the Lean proof. **c,** Analytical and finite-element (FE) shear traction before crack advance, normalized by the interface strength $\tau_c$, at the theoretical high-resistance onset load. **d,** Load amplitudes required by the strength and energy criteria. Filled circles mark the shortest admissible extensions at onset. The open circle marks the excluded endpoint $\Delta = L$. **e,f,** FE shear stress fields $S_{12}$ for prescribed candidate extensions (orange segments) at $G_c = 0.5G^*$ and $1.5G^*$, respectively. The imposed displacement jump is fixed within each panel. The resulting set classifies initiation admissibility. Propagation length selection is not modeled.

## Extending the foundation across the open theory pool

P1–P3 apply the workflow to three problems in elastic and interfacial fracture, a small corner of what the foundation is built to support. Because the core contains no material law, entering any of the 18 pool directions (**Fig. 1a**) requires adding a pool module with explicit physical hypotheses (and, where needed, promoting missing mathematics to the core), while the shared core, convention checks and human–AI workflow transfer unchanged. Frontier problems across these directions typically face at least one of three recurring demands: nonlocal operators whose reduced models are easier to analyze than real specimens, coupled-field questions that sharpen over time, and time-dependent systems too large to evaluate inside a proof kernel. We illustrate how the architecture meets each demand with one focused probe (P4–P6, detailed in Methods and Supplementary Section S8, Table S6, Figs. S4–S6 and Problems 4–6). These probes demonstrate architectural transferability, not the boundaries of its reach.

**Scaling to nonlocal nonlinear operators while guarding physical fidelity (P4).** Nonlocal operators recur across frictional interface contact (D08), crack-tip shielding (D15) and nonlocal continua (D16). Their reduced equations are often mathematically solvable even when their fidelity to real specimens is uncertain, so the foundation must certify the first without implying the second. In our probe of frictional interface sliding, where slip at one point alters traction across the whole interface, statement review (H1) first fixes the mixed tangential load before solving for slip. Lean then pairs D08 interface bridges with the core ResidualCertification theorem to certify a unique reduced solution with positive contact pressure and spatially varying slip direction. Independent three-dimensional contact simulations [38] nonetheless miss their tolerances, and the library records both outcomes side by side (Supplementary

Section S9, Fig. S4 and Problem 4). The same separation transfers to any problem whose reduced model is more tractable than the physical specimen it represents.

**Upgrading multiphysics claims by reusing established bridges (P5).** Coupled-field fracture, including hydrogen-assisted, thermal and electrochemical cracking, advances by sharpening questions over time, and each stronger claim should reuse physical bridges already verified. In our hydrogen probe, absorbing-slab diffusion solutions [39] are combined with the pool’s hydrogen-resistance bridge (D17) [40] and the core Griffith criterion. Lean proves that two diffusion histories with identical whole-specimen thermal desorption signals [41,42] lead to opposite outcomes: one stays safe for all time whereas the other initiates a crack after a delay. An analytically evaluated single-face flux separates them immediately. Proof-term inspection confirms that this strengthened theorem invokes the D17 bridge unchanged (Supplementary Section S10, Fig. S5, Listing S3 and Problem 5). Although the reduced model assumes constant diffusivity and omits spatially varying transport, kinetics and crack growth [43], the pattern of strengthening a claim on an unchanged constitutive bridge transfers to any coupled field in the pool.

**Linking kernel proofs to external certificates on large transient systems (P6).** Viscoelastic and soft-material fracture (D11, D12), crack dynamics (D13) and fatigue (D14) lead to discretized systems far too large to evaluate inside a proof kernel. The architecture therefore proves exact structural statements in Lean and delegates large numerical bounds to independently replayed certificates. In our viscoelastic probe [44], Lean proves an exact reflection symmetry and identical global creep histories for all $t \geq 0$ directly on a 13,675-coordinate discrete Maxwell system (invoking D01, D02, D12 and the promoted core coercivity lemma in auxiliary proofs), together with a general framework for all-time error bounds [45]. The local threshold split rests explicitly on an externally replayed 48-bit certificate, while finite-element checks show that it vanishes as specimen half-width grows from $H = 4$ to $H = 8$ [44,46] (Supplementary Section S11, Fig. S6 and Problem 6). This division between kernel proof and certified computation allows formal verification to reach large-scale transient mechanics.

## Discussion

*fracture_lean* adds a verification layer that current formal and computational tools leave open. Formal libraries now accumulate mathematics and shared physical definitions [8–10], autoformalized code can remain formally valid yet drift in physical meaning [14], and scientific agents orchestrate solvers and literature workflows [23,24]. None of these is designed to check whether a borrowed physical quantity, convention or theorem still means what a downstream calculation assumes. Through pre-constitutive layering (**Fig. 1**), observable-anchored adapters (**Fig. 2**) and a bidirectional human–AI workflow (**Fig. 3**), *fracture_lean* makes that physical check explicit and machine-checkable.

Our six studies highlight three broader lessons for computational mechanics. First, formal deduction clarifies physical modeling rather than replacing it. Even for identical mechanical fields, competing physical laws, such as alternative frictional work models [36,37] or fracture-nucleation criteria [47,48], can predict different failure outcomes and must stay explicit as model premises. Second, non-identifiability results expose intrinsic measurement blind spots (P2, P5 and, via an external certificate, P6). When symmetry or spatial averaging causes distinct local crack states to produce identical global responses (such as equal compliance, whole-specimen desorption or global creep), mesh refinement or higher-precision sampling of that global signal cannot recover the local state. Separating the regimes requires a targeted local observable, such as a near-tip displacement mode or a single-face flux. Third, retaining failed numerical benchmarks alongside passing proofs (Supplementary Sections S7–S11 and Tables S6 and S7) maps where formal deduction ends and specimen fidelity takes over.

Practical limitations remain. Formalizing new continuum machinery, such as weak-solution spaces on cracked domains, still requires substantial mathematical effort, and large-scale numerical verification cannot yet run entirely inside the Lean kernel. As AI tools enter daily research [18–24], this boundary defines a clear division of labor. Automated proof search [12,13] can increasingly handle local deductive obligations, while human researchers remain responsible for problem formulation, observable design, constitutive choices and scientific scope [11,25]. With verified results reusable by name, researchers can spend less effort re-deriving and re-checking earlier work and more on formulating new questions and physical models.

The architecture is built to grow far beyond the six studies reported here. Each new theory enters as a pool module with stated hypotheses, while proved mathematics can return to the core so each study eases the next. Pool directions not yet used by these studies, including graded media (D09), ductile fracture (D10), crack dynamics (D13), fatigue (D14) and size effects (D18), remain open alongside multi-mechanism combinations. Because all six studies come from one group, the decisive next test is independent adoption: external investigators importing published theories, stating their assumptions and extending them without rebuilding the core (step-by-step usage guide in Supplementary Section S12, Fig. S7 and Listing S4). If that migration succeeds, machine-checked cumulative research can grow into a community-scale foundation for fracture and continuum mechanics.

# Methods

## Library architecture and convention checks

In Lean 4, *fracture_lean* implements the three-layer architecture (**Fig. 1a**) as separated namespaces totaling 1,005 Lean modules and 551 foundation claims (Supplementary Sections S1–S3, Table S1 and Fig. S1). Core root modules provide material-free calculus, convention transformations, abstract criteria and operator estimates parameterized over arbitrary domains and operators. Above the core, domain modules D01–D18 and method module M01 encode literature theories together with explicit hypothesis structures and source-anchored metadata validated automatically against repository declarations. Independent problem modules reside in isolated directories with zero problem-to-problem proof imports, ensuring independent compilation and auditing (Supplementary Sections S3 and S4). Reusable estimates extracted from individual studies (**Fig. 3b**) are stripped of specimen-specific constants and reproved in standalone core modules against minimal operator assumptions (Supplementary Sections S4 and S12).

Convention and physical-model boundaries (**Fig. 2**) are enforced directly in Lean types and bridge theorems rather than informal documentation (Supplementary Section S5, Table S3, Fig. S2 and Listing S2). Reversible notation differences (such as complex mode-II sign conjugation between $K=K_{\mathrm{I}}-iK_{\mathrm{II}}$ and $K=K_{\mathrm{I}}+iK_{\mathrm{II}}$, or bimaterial reference-length phase rescaling for positive $l, l'>0$) require explicit adapters proved to reconstruct the identical leading near-tip traction at fixed $r>0$, crack frame, material ordering and length unit. Each adapter is paired with a negative control verifying that non-invariant components change under nontrivial shifts, alongside executable semantic checks on concrete inputs. Admissible elastic constants ($E>0$, $-1<\nu<1/2$) are stated as explicit hypotheses, square-root branches are recorded explicitly and dimensional wrappers check unit compatibility where invoked. Mechanics-altering choices, such as plane-stress versus plane-strain effective moduli ($E^*=8\mu/(1+\kappa)$) and competing constitutive or work laws (such as ERRM-1 versus ERRM-2/3), are encoded as distinct types or explicit premises inherited by downstream theorems.

## Formal verification, human review and dependency tracing

All formal proofs were checked in Lean 4.35.0 against pinned Mathlib and Physlib versions (lean-toolchain and lake-manifest.json). Recursive axiom checks confirm that every registered theorem uses only Lean’s three standard axioms (propext, Classical.choice and Quot.sound, Supplementary Section S2). Whenever a scientific claim is strengthened, it is archived as a separate target so its proof structure and dependencies can be compared directly with the earlier statement (Supplementary Section S13 and Fig. S8). Automated checks link source references and equation anchors to formal declaration names to catch unintended statement changes, while physical applicability remains a human judgment (Supplementary Section S5).

Kernel compilation and scientific review are tracked separately across three stages aligned with **Fig. 3a** (Supplementary Section S6). Statement review (H1) checks physical assumptions, conventions and observables before freezing the formal target. Any subsequent change to a scientific claim triggers re-review (H2), and final scope review (H3) evaluates the certified theorem alongside independent numerical checks. In the evaluated release, all 551 foundation claims and all 141 problem submission records for P1–P6 carried recorded H3 sign-off following independent second-investigator review. To quantify reuse transparently, dependency scripts recursively traverse all constants referenced in each theorem’s type and proof body across all 272 registered targets in P1–P6 (Supplementary Sections S2, S4 and S6, and Table S2).

## Analytical setup and formal scope across P1–P6

Each study separates kernel-checked deductions from explicit analytical premises and open extensions (Supplementary Section S8, Table S6 and Problems 1–6). In P1 (regular star cracks), conformal mapping and D03 coefficient bridges yield the Williams coefficients and conditional convergence-radius bounds, while analytic continuation, non-removable-singularity hypotheses and arbitrary-precision Arb enclosures [49,50] enter as explicit external premises (Supplementary Problem 1). In P2 (equal-compliance continua), two antiplane slit-disk specimens are analyzed in the mean-zero Sobolev energy space using a proved three-patch slit Poincaré inequality, a coercive material operator and a canonical radial trace at $r=1/4$. A separately audited Lean extension proves radius invariance of the normalized first angular mode across $0<r\leq 1/4$, whereas pointwise $K_{\mathrm{III}}$ regularity [34,35] and crack-advance energy-release bridges remain open (Supplementary Problem 2). In P3 (finite interface initiation), equal-width Cauchy principal-value integration on a fixed-source frictional sliding branch establishes ERRM-1 work properties and complete admissible length sets, with companion proofs invoking D05 and D08 and alternative work laws (ERRM-2 and ERRM-3 [36,37]) kept as distinct models (Supplementary Section S7, Fig. S3 and Problem 3).

The three cross-regime probes follow the same premise-separation design. In P4 (nonlocal interface sliding), a prescribed mixed tangential load is certified in logarithmic coordinates $t=\log(r/r^*)$ via weighted-Wiener residual bounds, Fréchet linearization, a uniform inverse bound and core ResidualCertification, leaving general-data invertibility as a named hypothesis (Supplementary Section S9, Fig. S4 and Problem 4). In P5 (hydrogen transport), absorbing-slab sine mixtures combine with the D17 resistance bridge [40] and the core Griffith criterion to prove exact bulk inventory equality alongside delayed initiation splitting, while the delayed single-face flux gap is evaluated analytically separately from the endpoint-flux Lean theorem (Supplementary Section S10, Fig. S5, Listing S3 and Problem 5). In P6 (viscoelastic transient response), state reflection on the 13,675-coordinate symmetrized discrete Maxwell system proves exact global creep equality for all $t \geq 0$ and general exponential-defect bounds [45], whereas formalizing the externally replayed 48-bit local certificate inside Lean remains open (Supplementary Section S11, Fig. S6 and Problem 6).

### Independent numerical verification and human–AI collaboration

Every formal result is paired with independent numerical computations matched in geometry, loading, normalization and target observable (Supplementary Section S14 and Table S7). Specifically, verification uses quarter-point sector finite elements with a straight-crack control in P1, antiplane-constrained three-dimensional solid elements cross-checked against enriched-Galerkin and $J$-integral sequences in P2, and boundary-element, Mellin–Fourier, direct traction–slip quadrature and plane-strain contact finite elements in P3 (Supplementary Section S7). For the cross-regime probes, we use Fourier–Galerkin solvers and three-dimensional contact finite elements [38] in P4, finite-difference, finite-element and finite-volume solvers (including spatially varying diffusivity tests) in P5, and modal, Krylov and continuum finite-element models at $H=4$ and $H=8$ in P6. All failed validation tolerances and sensitivity controls, including window sweeps in P4, short-extension envelope misses in P3, coarse-grid flux misses in P5 and boundary-size sensitivity in P6 [44,46], are retained alongside passing checks in Supplementary Section S14 and Problems 1–6.

Throughout the workflow, human investigators selected the fracture problems, designed the physical models and observables, fixed the formal targets at H1 and carried out final scientific-scope review (gate H3, Supplementary Section S6 and Table S4). Working within the assumptions, observables and formal targets fixed by the authors, large language models (Claude Opus 5.5 for formalization strategies and GPT-6 Astra for proof construction and verification scripting) wrote most of the Lean proof code and verification scripts, as in recent AI-driven formalization [12,13]. Every formal statement was checked by the Lean 4 kernel, and all scientific interpretations rest with the human authors. Data panels were generated programmatically from verified data, schematic panels were drawn by the authors, and no generative AI image tools were used.

## Data availability

The verification data generated in this study, including the Lean build and axiom-audit outputs, the claim records, the dependency-closure tables underlying Supplementary Table S2, and the inputs, outputs and convergence sequences of all independent numerical checks (Supplementary Section S14), will be deposited in Zenodo under a CC BY 4.0 licence and made publicly available upon journal publication. Summary results supporting the findings are provided in the Supplementary Information.

## Code availability

The source code of *fracture_lean*, including the Lean 4 library, dependency files (lean-toolchain and lake-manifest.json), verification scripts and independent numerical solver scripts, will be publicly available on GitHub (https://github.com/YanChen32/fracture_lean) and archived on Zenodo upon publication (Supplementary Section S14).

## Author contributions

Yan Chen: Conceptualization, Methodology, Software, Validation, Resources, Formal analysis, Investigation, Visualization, Funding acquisition, Writing – original draft, Writing – review & editing.

Kai Kang: Methodology, Validation, Resources, Writing – review & editing, Visualization. Yuhan Shen: Validation, Resources, Writing – review & editing, Visualization. Teng Tu: Validation, Writing – review & editing, Visualization. Yilun Liu: Methodology, Validation, Resources, Writing – review & editing, Visualization, Project administration, Funding acquisition.

## Competing interests

The authors declare no competing interests.

## Acknowledgements

The authors acknowledge financial support from the National Key Research and Development Program of China (2024YFA1209801), the National Natural Science Foundation of China (12302140, 12325204), the China Postdoctoral Science Foundation (2023M732794, 2025T180517) and the Scientific Research Program of Shaanxi Province (2023JC-XJ-02).

## References

[1] Yang, W., Feng, X.-Q. and Gao, H. Outstanding issues and emerging frontiers in fracture mechanics. International Journal of Fracture 250, 10 (2026). https://doi.org/10.1007/s10704-025-00907-6

[2] Williams, M. L. On the stress distribution at the base of a stationary crack. Journal of Applied Mechanics 24, 109–114 (1957). https://doi.org/10.1115/1.4011454

[3] Muskhelishvili, N. I. Some Basic Problems of the Mathematical Theory of Elasticity. Noordhoff (1953).

[4] Rice, J. R. A path independent integral and the approximate analysis of strain concentration by notches and cracks. Journal of Applied Mechanics 35, 379–386 (1968). https://doi.org/10.1115/1.3601206

[5] Eshelby, J. D. The elastic energy-momentum tensor. Journal of Elasticity 5, 321–335 (1975). https://doi.org/10.1007/BF00126994

[6] Leguillon, D. Strength or toughness? A criterion for crack onset at a notch. European Journal of Mechanics A/Solids 21, 61–72 (2002). https://doi.org/10.1016/S0997-7538(01)01184-6

[7] de Moura, L. and Ullrich, S. The Lean 4 theorem prover and programming language. In Automated Deduction CADE 28, 625–635 (2021). https://doi.org/10.1007/978-3-030-79876-5_37

[8] The mathlib Community. The Lean mathematical library. In Proceedings of the 9th ACM SIGPLAN International Conference on Certified Programs and Proofs, 367–381 (2020). https://doi.org/10.1145/3372885.3373824

[9] Tooby-Smith, J. HepLean: Digitalising high energy physics. Computer Physics Communications 308, 109457 (2025). https://doi.org/10.1016/j.cpc.2024.109457

[10] Bobbin, M. P. et al. Formalizing chemical physics using the Lean theorem prover. Digital Discovery 3, 264–280 (2024). https://doi.org/10.1039/D3DD00077J

[11] Tooby-Smith, J. Formalizing the stability of the two Higgs doublet model potential into Lean: identifying an error in the literature. arXiv:2603.08139 (2026). https://arxiv.org/abs/2603.08139

[12] Hubert, T. et al. Olympiad-level formal mathematical reasoning with reinforcement learning. Nature 651, 607–613 (2026; published online 12 November 2025). https://doi.org/10.1038/s41586-025-09833-y

[13] Tsoukalas, G. et al. Advancing mathematics research with AI-driven formal proof search. Science 394, 234–239 (2026). https://doi.org/10.1126/science.aej2213

[14] Meadows, J., Zhang, L. and Freitas, A. FormalScience: Scalable Human-in-the-Loop Autoformalisation of Science with Agentic Code Generation in Lean. Proceedings of the 64th Annual Meeting of the Association for Computational Linguistics Volume 1 Long Papers, 23059–23077 (2026). https://aclanthology.org/2026.acl-long.1057/

[15] Yin, W. W., Taylor, J. M., Englund, D. R. and Koppens, F. H. L. AxQM: A Textbook-Scale Benchmark for Formal Proof Synthesis in a Library of Finite-Dimensional Quantum Mechanics. arXiv:2609.05157 (2026). https://arxiv.org/abs/2609.05157

[16] Eischen, J. W. Fracture of nonhomogeneous materials. International Journal of Fracture 34, 3–22 (1987). https://doi.org/10.1007/BF00042121

[17] Rice, J. R. Elastic fracture mechanics concepts for interfacial cracks. Journal of Applied Mechanics 55, 98–103 (1988). https://doi.org/10.1115/1.3173668

[18] Raissi, M., Perdikaris, P. and Karniadakis, G. E. Physics-informed neural networks: A deep learning framework for solving forward and inverse problems involving nonlinear partial differential equations. Journal of Computational Physics 378, 686–707 (2019). https://doi.org/10.1016/j.jcp.2018.10.045

[19] Ni, B. and Buehler, M. J. MechAgents: Large language model multi-agent collaborations can solve mechanics problems, generate new data, and integrate knowledge. Extreme Mechanics Letters 67, 102131 (2024). https://doi.org/10.1016/j.eml.2024.102131

[20] Cornelio, C. et al. Combining data and theory for derivable scientific discovery with AI-Descartes. Nature Communications 14, 1777 (2023). https://doi.org/10.1038/s41467-023-37236-y

[21] Cory-Wright, R., Cornelio, C., Dash, S., El Khadir, B. and Horesh, L. Evolving scientific discovery by unifying data and background knowledge with AI Hilbert. Nature Communications 15, 5922 (2024). https://doi.org/10.1038/s41467-024-50074-w

[22] Ruan, K. et al. Discovering physical laws with parallel symbolic enumeration. Nature Computational Science 6, 53–66 (2026, online 2025). https://doi.org/10.1038/s43588-025-00904-8

[23] Miao, J., Davis, J. R., Zhang, Y., Pritchard, J. K. and Zou, J. Reimagining research papers as interactive and reliable AI agents. Nature 658, 1272–1280 (2026). https://doi.org/10.1038/s41586-026-11044-y

[24] Ding, K. et al. SciToolAgent: a knowledge-graph-driven scientific agent for multitool integration. Nature Computational Science 5, 962–972 (2025). https://doi.org/10.1038/s43588-025-00849-y

[25] MacKnight, R., Novitskiy, I. M., Radadiya, R. and Gomes, G. Provenance grounds trust in autonomous science. Nature Computational Science 6, 804–807 (2026). https://doi.org/10.1038/s43588-026-01035-4

[26] Olver, P. J. Conservation laws in elasticity. II. Linear homogeneous isotropic elastostatics. Archive for Rational Mechanics and Analysis 85, 131–160 (1984). https://doi.org/10.1007/BF00281448

[27] Cotterell, B. and Rice, J. R. Slightly curved or kinked cracks. International Journal of Fracture 16, 155–169 (1980). https://doi.org/10.1007/BF00012619

[28] Suo, Z. and Hutchinson, J. W. Interface crack between two elastic layers. International Journal of Fracture 43, 1–18 (1990). https://doi.org/10.1007/BF00018123

[29] Rice, J. R. and Sih, G. C. Plane problems of cracks in dissimilar media. Journal of Applied Mechanics 32, 418–423 (1965). https://doi.org/10.1115/1.3625816

[30] Liu, Z.-E. and Wei, Y. A semi-analytical solution to the stress intensity factors of branched cracks. Journal of the Mechanics and Physics of Solids 179, 105351 (2023). https://doi.org/10.1016/j.jmps.2023.105351

[31] Wang, B., Wei, Y. and Gao, H. From Muskhelishvili potentials to Williams crack-tip expansions. Journal of the Mechanics and Physics of Solids 214, 106689 (2026). https://doi.org/10.1016/j.jmps.2026.106689

[32] Westmann, R. A. Pressurized star crack. Journal of Mathematics and Physics 43, 191–198 (1964). https://doi.org/10.1002/sapm1964431191

[33] Hello, G., Ben Tahar, M. and Roelandt, J.-M. Analytical determination of coefficients in crack-tip stress expansions for a finite crack in an infinite plane medium. International Journal of Solids and Structures 49, 556–566 (2012). https://doi.org/10.1016/j.ijsolstr.2011.10.024

[34] Kondrat’ev, V. A. Boundary value problems for elliptic equations in domains with conical or angular points. Transactions of the Moscow Mathematical Society 16, 227–313 (1967; English translation).

[35] Grisvard, P. Elliptic Problems in Nonsmooth Domains. Pitman (1985).

[36] Graciani, E. and Mantič, V. Evaluation of the incremental ERR in interface cracks with frictional contact and its application in the coupled criterion of finite fracture mechanics. Comptes Rendus Mécanique 353, 1365–1383 (2025). https://doi.org/10.5802/crmeca.319

[37] Herrera-Garrido, M. A., Mantič, V. and Leguillon, D. Application of the coupled criterion to interface crack growth in the end-notched flexure test considering friction between the crack faces. International Journal of Fracture 249, 53 (2025). https://doi.org/10.1007/s10704-025-00866-y

[38] Herrera-Garrido, M. A. and Mantič, V. Stress singularities in the generalised Comninou frictional contact model for interface cracks in anisotropic bimaterials. Journal of the Mechanics and Physics of Solids 203, 106214 (2025). https://doi.org/10.1016/j.jmps.2025.106214

[39] Crank, J. The Mathematics of Diffusion. Second edition. Clarendon Press (1975).

[40] Martínez-Pañeda, E., Golahmar, A. and Niordson, C. F. A phase field formulation for hydrogen assisted cracking. Computer Methods in Applied Mechanics and Engineering 342, 742–761 (2018). https://doi.org/10.1016/j.cma.2018.07.021

[41] Zaika, Y. V. and Kostikova, E. K. Hybrid model of hydrogen thermal desorption from structural materials. Academia Materials Science 2 (2025). https://doi.org/10.20935/AcadMatSci7591

[42] Raina, A., Deshpande, V. S. and Fleck, N. A. Analysis of thermal desorption of hydrogen in metallic alloys. Acta Materialia 144, 777–785 (2018). https://doi.org/10.1016/j.actamat.2017.11.011

[43] Hussein, A., Charles, Y., Kömi, J. and Javaheri, V. A coupled fully kinetic hydrogen transport and ductile phase-field fracture framework for modeling hydrogen embrittlement. International Journal of Plasticity 204, 104765 (2026). https://doi.org/10.1016/j.ijplas.2026.104765

[44] Guo, J., Zehnder, A. T., Creton, C. and Hui, C.-Y. Time dependent fracture of soft materials: linear versus nonlinear viscoelasticity. Soft Matter 16, 6163–6179 (2020). https://doi.org/10.1039/D0SM00097C

[45] Jawecki, T., Auzinger, W. and Koch, O. Computable upper error bounds for Krylov approximations to matrix exponentials and associated phi-functions. BIT Numerical Mathematics 60, 157–197 (2020). https://doi.org/10.1007/s10543-019-00771-6

[46] Graham, G. A. C. The correspondence principle of linear viscoelasticity theory for mixed boundary value problems involving time-dependent boundary regions. Quarterly of Applied Mathematics 26, 167–174 (1968). https://doi.org/10.1090/qam/99860

[47] Bourdin, B., Francfort, G. A. and Marigo, J.-J. Numerical experiments in revisited brittle fracture. Journal of the Mechanics and Physics of Solids 48, 797–826 (2000). https://doi.org/10.1016/S0022-5096(99)00028-9

[48] Lopez-Pamies, O., Dolbow, J. E., Francfort, G. A. and Larsen, C. J. Classical variational phase-field models cannot predict fracture nucleation. Computer Methods in Applied Mechanics and Engineering 433, 117520 (2025). https://doi.org/10.1016/j.cma.2024.117520

[49] Johansson, F. Arb: Efficient arbitrary-precision midpoint-radius interval arithmetic. IEEE Transactions on Computers 66, 1281–1292 (2017). https://doi.org/10.1109/TC.2017.2690633

[50] Johansson, F. Numerical integration in arbitrary-precision ball arithmetic. In Mathematical Software – ICMS 2018, Lecture Notes in Computer Science 10931, 255–263 (2018). https://doi.org/10.1007/978-3-319-96418-8_30